\documentclass[aps,prd,nofootinbib,amsfonts,amssymb,amsmath,letterpaper,showkeys,10pt,reprint,floatfix,inbib]{revtex4-2}

\usepackage{tensor,mathtools,graphicx,enumitem} 
\usepackage[colorlinks=true,allcolors=blue]{hyperref} 

\usepackage[brazil,english]{babel}
\usepackage[normalem]{ulem}
\usepackage{float}
\usepackage{amssymb,amsmath,amsthm,enumitem}
\usepackage[scr=rsfs]{mathalpha}
\usepackage{empheq}
\usepackage{graphicx}
\usepackage{relsize}
\usepackage{cancel}
\usepackage{verbatim} 
\usepackage{bbold}
\usepackage{braket}
\usepackage{xcolor}
\usepackage{tabularx}
\usepackage{booktabs}
\usepackage{indentfirst}
\usepackage{hyperref}
\usepackage{wrapfig}
\usepackage[font={small, stretch=1.0} , justification=justified]{caption}

\pdfoutput=1 

\newcommand{\Tr}{\operatorname{Tr}}   
\newcommand{\dket}[1]{\ket{#1}\!\rangle}   
\newcommand{\Pket}{\ket{\Psi}\!\rangle}    
\newcommand{\dbra}[1]{\langle\!\bra{#1}}   
\newcommand{\dbraket}[1]{\langle\!\braket{#1}\!\rangle} 
\newcommand{\ketbra}[2]{\ket{#1}\!\bra{#2}}

\begin{document}

\title{Covariant quantum clocks beyond semiclassical states: probing quantum time dilation for coherent superpositions of boosts and accelerations}



\author{Eduardo A. B. Oliveira}
\email{eduardo.amancio@unesp.br}
\affiliation{Instituto de F\'isica Te\'orica, Universidade Estadual Paulista, \\ Rua Dr. Bento Teobaldo Ferraz, 271 - Bloco II, 01140-070 S\~ao Paulo, S\~ao Paulo, Brazil}

\author{Andr\'e G. S. Landulfo}
\email{andre.landulfo@ufabc.edu.br} 
\affiliation{Centro de Ci\^encias Naturais e Humanas, Universidade Federal do
ABC,\\  Avenida dos Estados, 5001, 09210-580 Santo André, S\~ao Paulo, Brazil}


\begin{abstract}
Quantum Clocks have been widely studied in the field of quantum foundations and its interplay with gravity. They serve as a promising tool for probing potential low-energy effects in quantum gravity and solving some of its conceptual puzzles. 
In a recent work, we have proposed a spacetime covariant approach for inertial and accelerated relativistic quantum clocks in first quantization. Our proposal relies on the decomposition of the (quadratic) Hamiltonian constraint in positive- and negative-mass sectors, which allows one to compute the relational evolution of the system directly in terms of the clock's proper-time and obtain a notion of ``quantum time dilation'' between pairs of quantum clocks. 
In the present work, we further explore some of the consequences of this covariant approach.  First, we do a detailed analysis of the physical inner product in the presence of foliation constraints and their implications for unitarity of the global conditional time evolution. Then, we consider some novel applications of quantum time dilation for coherent superpositions of boosts and of accelerations. This allows us to go beyond the purely quasiclassical states analyzed previously and consider clocks whose center-of-mass states are genuinely quantum. By computing the conditional density operator $\rho_{\tau_2|\tau_1}$ encoding the quantum probability distribution between proper-time observables of two clocks we are able to show that: (i) such states present nontrivial quantum coherences between the quasiclassical peak values for time dilation in $\rho_{\tau_2|\tau_1}$ and (ii) there is a transient interference in the conditional probabilities for proper time measurements when the quasiclassical states in the superposition have nontrivial overlaps.
\end{abstract}

\keywords{Quantum Clocks, Accelerated Quantum Clocks, covariant particle mechanics, Relativistic Quantum Mechanics}

\maketitle

\section{Introduction} \label{sec:introduction} 

The quest for a satisfactory theory of quantum gravity is one of the longest-standing and most formidable challenges in contemporary physics. For several decades, most theoretical and experimental efforts were concentrated on high-energy regimes, where quantum-gravitational phenomena are most naturally expected to become prominent~\cite{DeWitt1967,Weinberg1979,Ashtekar1986,Rovelli2004,Polchinski1998,Thiemann2007}.

In recent years, however, there has been a marked increase in interest in the possibility of probing quantum-gravitational phenomena at low energies~\cite{waldbruck,waldbruck2,wald,BRovelli,ofek}. A growing body of work suggests that genuinely quantum aspects of gravity may become experimentally accessible within the next few decades through precision tabletop experiments, matter-wave interferometry, and tests involving gravitationally mediated entanglement~\cite{MV,Bose,aspelmeyeressay,aspelmeyertalk}. This emerging program raises a number of fundamental conceptual questions, particularly concerning how physical processes should be described when spacetime itself can no longer be regarded as a fixed classical background.

The meaning of time is especially subtle in this context. In conventional quantum theory, time is usually treated as an external classical parameter rather than as a dynamical observable. In a theory in which spacetime is itself subject to quantum fluctuations, however, this distinction becomes difficult to sustain. The construction of meaningful temporal observables, the physical role of quantum clocks, and the definition of evolution relative to internal degrees of freedom therefore become central issues~\cite{pauli,unruhwald}.

These questions are, of course, not new. Since the first attempts to canonically quantize gravity \cite{CQG}, it was realized that a background-independent theory such as General Relativity (GR) has a Hamiltonian constrained to vanish, $\mathcal{H}_{GR} \approx 0$, due to the gauge symmetry associated with diffeomorphism invariance. Upon quantization, this gives rise to the constraint equation $H\Pket = 0$, known as the Wheeler--DeWitt equation, which is one facet of the so-called ``problem of time''. This refers to the seeming contradiction that all states of the theory appear frozen, with no background notion of time evolution. One possible resolution comes from the fact that any time evolution in a background-independent theory must be defined intrinsically, through correlations between physical systems that serve as reference clocks and other systems that evolve with respect to them. To put it briefly, systems evolve with respect to one another.

For a fully quantum theory, the clocks themselves must be quantum-mechanical dynamical systems, subject to the laws and uncertainties of quantum mechanics. Attempts to parametrize time evolution by means of dynamical variables in quantum clocks, for systems globally subject to a Wheeler--DeWitt constraint equation, date back at least to the seminal work of Page and Wootters \cite{PW}. Since then, many works have built on this idea, applying quantum clocks and the Page--Wootters (PW) mechanism to a variety of scenarios \cite{PW, giovanetti, flaminiaSTQRFs, smithQC1, trinity, trinity2, bruckTBell, bruckD1, bruckD2, unruh, bruckQCG, aharonov}, including nonrelativistic toy models. Of most interest in this context of low-energy quantum-gravity phenomenology are works analyzing {\em relativistic} quantum clocks and how they may describe effects such as temporally delocalized events and superpositions of proper-time dilations \cite{trinity2, smithQC1, flaminiaSTQRFs, dudu}.

Recently, we made our own contribution to the field \cite{dudu}, proposing a fully covariant approach to relativistic quantum clocks in first quantization with a quantized center of mass, which can be dynamically accelerated via suitable couplings with external fields. In that work, we were able to (i) address previous claims in the literature that accelerated clocks should exhibit nonunitary time evolution, showing instead that a clock accelerated by an arbitrary external vector field (including any electromagnetic (EM) interaction) always undergoes unitary evolution when the coupling is defined in a relativistically invariant way\footnote{The case of a scalar field is slightly more subtle, as it contributes to the clock's mass operator, coupling its internal and external degrees of freedom \cite{dudu}.}, and (ii) revisit the notion of ``quantum time dilation'' (QTD) introduced in \cite{smithQC1}, for which we propose a different, though related, definition based on the coherences of a conditional density matrix $\rho_{\tau_2|\tau_1}$ associated with proper-time measurements on a `target' clock 2, given that a `reference' clock 1 reads proper time $\tau_1$. One important limitation of our previous work is that our concrete analysis of QTD was restricted to clocks prepared in quasiclassical states: either Gaussian packets, in the case of inertial clocks, or coherent harmonic-oscillator states, for clocks accelerated by a uniform magnetic field. While these states allowed us to  validate our framework — obtaining a time-dilation profile that recovers the correct classical limit, along with coherent quantum fluctuations around the expected classical value — they form a very special subclass of states within the theory's physical Hilbert space, and may misleadingly obscure some of its more distinctively ``quantum'' features. 

Thus, in the present work, we extend our previous results by analyzing scenarios in which our `target' clocks are prepared in coherent superpositions of such quasiclassical states. In these scenarios, we find distinct peaks of quantum coherence located between the classical probability peaks for time dilation, revealing a coherent profile that goes beyond the simple, localized Gaussian case obtained previously, with peaks that are clearly ``detached'' from the diagonal ones representing the conditional probabilities. Such a profile should be easier to detect experimentally and more useful for indefinite-causal-order protocols \cite{ICO1,ICO2}. A second feature of these scenarios is a transient interference profile in the conditional probability distribution of $\tau_2$ measurements, arising when the quasiclassical packets in the superposition are nonorthogonal. This interference occurs on time scales over which the two branches of time dilation overlap. 

Finally, we also carry out a more systematic analysis of the unitarity of the conditional time evolution in scenarios involving multiple clocks. In these scenarios, it is necessary to introduce  global constraints corresponding to a ``time foliation'' of our Hilbert space in order to obtain a meaningful notion of simultaneity for (possibly spacelike-separated) events between multiple clocks, and a commensurable notion of time evolution among them. In our previous work, we proved unitarity of the \textit{local} time evolution of each clock and, in the particular examples with quasiclassical clock states, also obtained unitary \textit{global} evolution. We did not, however, prove in general that the \textit{global} evolution, including the foliation constraints, is unitary. Here we show that introducing these constraints does not spoil global unitarity, at least for free clocks and for clocks coupled to stationary fields in a stationary foliation, and provided that our clock states do not mix positive and negative energy modes.

This paper is organized as follows. In Sec.~\ref{formalism}, we give a brief review of the formalism we have developed in Ref.~\cite{dudu}. In Sec.~\ref{unitarity}, we systematically develop the formal aspects of our approach in the presence of foliation constraints. In particular, we show how the inner product must be redefined in this {further-}constrained Hilbert space, and how unitarity of the conditional time evolution is preserved with respect to this new physical inner product. In Sec.~\ref{applications}, we present novel applications of our approach to QTD scenarios involving superpositions of quasiclassical clock states, analyzing both the interference in the conditional probability profiles and their coherence. In Sec.~\ref{conclusions}, we close with our final remarks.

\section{Review of the formalism} \label{formalism}

 Here, we briefly review the key aspects of our formalism, referring the reader to Ref.~\cite{dudu}  for a more comprehensive exposition. Let us first consider scenarios involving a single relativistic quantum clock in first quantization (the generalization to a finite number $N$ of such clocks is straightforward and will be discussed next). In our covariant treatment, the clock has four external degrees of freedom (d.o.f.), $\{x^\mu \mid \mu=0,\dots, 3\}$, corresponding to the spacetime position of its center of mass (CM). Additionally, it has one internal d.o.f., $q$, representing an internal dynamical variable that tracks its proper time. The five d.o.f. of the clock, $\{q, x^\mu\}$, along with  its conjugate momenta $\{P_q, P_\mu\}$, define a kinematical phase space $\mathcal{P}_{\rm kin}=\mathcal{P}_x \times \mathcal{P}_q$. However, these d.o.f. are not strictly independent; they are subject to local constraints representing the dispersion relation of the clock.\footnote{These constraints arise naturally in the covariant theory due to gauge symmetries associated with reparametrization invariance along the clock's worldline.} Classically, the local constraint for a free clock is given by
\begin{equation}
    H_{\rm free} = \sqrt{U_\alpha U^\alpha} \left(- \frac{P_\mu P^\mu}{M} + M \right) \approx 0, \label{H free}
\end{equation}
where
\begin{equation}
    M \equiv m + \mathcal{H}_q
\end{equation}
is the dynamical mass of the clock, which includes the internal energy contribution $\mathcal{H}_q$ associated with $q$,
\begin{equation}
    U^\mu \equiv \frac{dx^\mu}{ds}
\end{equation}
is its generalized 4-velocity, defined with respect to an arbitrary (not necessarily affine) parameter $s(\tau)$,\footnote{Consequently, its norm $\gamma(s)\equiv\sqrt{U_\alpha U^\alpha}$ is an arbitrary function of time, corresponding to a pure gauge variable.} and
\begin{equation}
    P_\mu \equiv - \frac{\partial L}{\partial U^\mu} = \frac{m U_\mu}{\sqrt{U_\alpha U^\alpha}}
\end{equation}
is (minus) the canonical momentum conjugate to $x^\mu$, which, for a free clock, corresponds to its mechanical 4-momentum.

The constraint hypersurface $\mathcal{P}_{\rm phys} \subset \mathcal{P}_{\rm kin}$, defined by the set of all points satisfying the constraint,
\begin{equation}
    \{p \in \mathcal{P}_{\rm kin} \mid H_{\rm free}(p)=0\},
\end{equation}
constitutes the physical phase space of the clock. The weak equality symbol, ``$\approx$'', denotes an equality that holds on the constraint surface $\mathcal{P}_{\rm phys}$ (but not necessarily throughout the entire kinematical phase space $\mathcal{P}_{\rm kin}$). We note that the quadratic constraint \eqref{H free} can be factorized into positive- and negative-mass components as
\begin{align}
    H_{\mathrm{free}}  &= -\frac{\sqrt{U_\alpha U^\alpha}}{M} H^{(+)}_{\mathrm{free}} H^{(-)}_{\mathrm{free}}, \label{H free dec}
\end{align}
where
\begin{align}\label{H-}
    H^{(\pm)}_{\rm free}\equiv   \sqrt{P^2} \pm M 
\end{align}
with $P^2 \equiv P_\mu P^\mu$. By assuming that the clock's internal energy $\mathcal{H}_q$ is bounded from below, and thus $M = m + \mathcal{H}_q > 0$), imposing the quadratic constraint $H_{\mathrm{free}} \approx 0$ is equivalent to enforcing the positive-mass linear constraint $H^{(-)}_{\mathrm{free}} \approx 0$.

The above procedure can be extended to include covariant couplings to external fields, which can dynamically accelerate the clock. A paradigmatic example is the coupling to an EM field $A^\mu(x)$. In this case, the mechanical momentum is given by $\Pi^\mu = P^\mu - eA^\mu$ ($e$ being the electric charge of the clock), and the positive-mass Hamiltonian constraint becomes:
\begin{equation}
    H^{(-)}_{\mathrm{EM}} = \sqrt{\Pi^2} - M \approx 0, \label{H(-) EM}
\end{equation}
where $\Pi^2 \equiv \Pi_\mu \Pi^\mu$.

Crucially, in both the free and EM case, the positive-mass constraints $H_\zeta^{(-)} \approx 0$, $\zeta \in \{\mathrm{free}, \mathrm{EM}\}$, are linear in the internal Hamiltonian $\mathcal{H}_q$. This linearity makes it straightforward to recover a local, relational notion of internal time evolution from the correlations between the internal state of the clock $q(\tau)$ (its ``time readings'') and its remaining external d.o.f., namely, its position $x^\mu(\tau)$. While this notion can be formalized classically via Dirac observables \cite{trinity}, we shall focus here on the quantized formalism. 

Upon quantization, the kinematical states of the clock are represented in a kinematical Hilbert space $\mathcal{H}_{\mathrm{kin}}= \mathcal{H}_x \otimes \mathcal{H}_{\mathrm{int}}$. The classical constraints on $\mathcal{P}_{\mathrm{kin}}$, $H_\zeta \approx 0$, are mapped onto linear operators acting on $\mathcal{H}_{\mathrm{kin}}$, yielding the Wheeler-DeWitt equation
\begin{equation}
    H_\zeta^{(-)} \Pket = 0, \qquad \zeta \in \{\mathrm{free}, \mathrm{EM}\}. \label{HP=0}
\end{equation}

The space of solutions to this equation constitutes the physical Hilbert space of our quantized theory, $\mathcal{H}_{\mathrm{phys}} \subset \mathcal{H}_{\mathrm{kin}}$. Using the relation $M = H_q + m$, we can see that the local constraints can be decomposed as
\begin{equation}
    H^{(-)}_\zeta = H_C + H_S, \label{H=C+S}
\end{equation}
where $H_C$ is the quantized internal clock Hamiltonian and $H_S$ is a Hamiltonian describing the CM d.o.f.\ of the clock\footnote{$H_C$ arises directly from the canonical quantization of $\mathcal{H}_q$ when the internal clock model has a classical counterpart. We note, however, that some clock models, such as spin systems, have no classical analog.}. This decomposition implies that any physical state $\Pket \in \mathcal{H}_{\mathrm{phys}}$ can be cast in the form of a history state:
\begin{equation}
    \Pket = \int d\tau \,\ket{\tau}_{\!C}\ket{\psi(\tau)}_{\!S}. \label{history}
\end{equation}
Here, $\ket{\tau}_C$ denotes the ``proper-time'' internal states of the clock, defined as those that transform covariantly under the action of the unitary evolution generated by $H_C$, such that $$\exp(-iH_C \tau')\ket{\tau}_{\!C} = \ket{\tau+\tau'}_C,$$ and satisfy the completeness relation
\begin{align}\label{comprel}
   \nu \int_G d\tau \ket{\tau}\!\bra{\tau} = \mathlarger{\mathbb{1}}_C
\end{align}
for a suitable choice of $\nu$, where $G$ is the 1-parameter group of all possible distinguishable values of $\tau$ and $\mathlarger{\mathbb{1}}_C$ is the identity ooperator in $\mathcal{H}_C$. For a nondegenerate clock, they can be  built from the energy eigenstates as
\begin{equation}
    \ket{\tau}_{\!C} \equiv \int d\mu(\epsilon) \ket{\epsilon}_{\!C} \,e^{-i\epsilon \tau + i g(\epsilon)},
\end{equation}
where $g(\epsilon)$ represents an arbitrary set of phases that define the fiducial state of the clock, $\ket{\tau=0}_{\!C}$. As a direct consequence of Eqs.~\eqref{HP=0} and~\eqref{H=C+S}, the conditional states of the clock's remaining d.o.f., $\ket{\psi(\tau)}_S$, obey the standard Schrödinger equation
\begin{equation}
    i\frac{d}{d\tau}\ket{\psi(\tau)}_{\!S} = H_S\ket{\psi(\tau)}_{\!S}.
\end{equation}

Consequently, the local proper-time evolution of each clock is always unitary, regardless of whether it is inertial or accelerated by an external electromagnetic field.\footnote{We emphasize here that we are neglecting the clocks' role as \textit{sources} of the field, treating them merely as test charges subject to a background field, an idealization of a laboratory control variable used to accelerate the clocks at a dynamically consistent level. This picture could change dramatically in regimes where one must account for the full quantum dynamics between the clocks and the field, including the entanglement of the clock with any virtual or real photons it may emit.} This result stems essentially from the mass-sector decomposition, which allows us to isolate the internal Hamiltonian $H_C$ linearly within the total constraint. In particular, for a charged clock, the conditional proper-time evolution reads
\begin{align}
    \ket{\psi(\tau)}_{\!S} &= e^{-iH_S \tau}\ket{\psi(\tau=0)}_{\!S} \nonumber \\ 
    &= e^{-i(m-\sqrt{\Pi^2}) \tau}\ket{\psi(\tau=0)}_{\!S}.
\end{align}
The spacetime representation of this proper-time parameterized family of conditional states is what we call the clock's ``worldfunction'' $\psi(x^\mu;\tau) \equiv \braket{x^\mu|\psi(\tau)}_{\!S}$. It is a covariant first-quantized correspondent of a worldline; while the latter yields an event $x^\mu(\tau)$ for each value of $\tau$, the former yields a ``spacetime wavefunction'' $\psi(x^\mu;\tau)$ for each value of $\tau$. This, in turn, allows us to compute the conditional probability density $P(x^\mu|\tau)=|\psi(x^\mu,\tau)|^2$ that a given clock is found at an event $x^\mu$ given that its proper time reads a certain value $\tau$. 

However, the situation is subtler for the global evolution of multiple clocks. The physical Hilbert Space that one obtains by simply composing the individual physical Hilbert subspaces of each clock
\begin{align}
    \bigotimes_{I=1}^N \mathcal{H}^{(I)}_{phys},
\end{align}
 or, equivalently, by applying the $N$ local Hamiltonian constraints in the composite kinematical Hilbert Space,
\begin{align}
    \mathcal{H}_{kin} \equiv \bigotimes_{I=1}^N \mathcal{H}^{(I)}_{kin}, \qquad \mathcal{H}_{phys} \equiv \bigcap_{I=1}^N \ker\bigl( H^{(-)}_I \bigl),
\end{align} 
where $I=1,\cdots, N$ label each clock, has many ``unphysical" solutions. They are unphysical in the sense that the proper times of different clocks can be completely uncorrelated, even when those clocks have overlapping histories. For such solutions, the clocks have no commensurable notion of time evolution with one another.
One paradigmatic example of these unphysical solutions are separable states $\Pket$ of the form

\begin{align}
    \Pket = \bigotimes_{I=1}^N \dket{\Psi_I}, \qquad H_I^{(-)}\dket{\Psi_I} = 0. 
\end{align}

\begin{figure}[H]
    \centering 
    \includegraphics[width=0.8\linewidth]{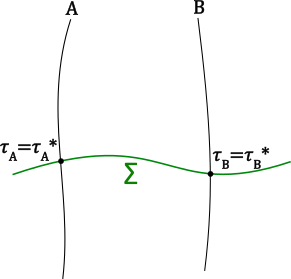}
    \caption{Classical worldlines of two pointlike clocks $A$ and $B$ {passing through spacelike separated events $p$ and $q$ in which} these clocks read proper times $\tau_A^*$ and $\tau_B^*$, respectively. These events can be meaningfully defined as simultaneous only after an appropriate choice of a simultaneity surface $\Sigma$ passing through both of them. }
    \label{foliation}
\end{figure}

To ensure that our clocks share a commensurable notion of time evolution, we must impose further (physically motivated) restrictions on our physical Hilbert space. Classically, defining a meaningful notion of simultaneity between spacelike-separated events--and thereby establishing a global time evolution with respect to a pointlike fiducial clock $A$ (see Figure \ref{foliation})--requires specifying an appropriate spacetime foliation $\Sigma_{\tau_A}$. In our quantum formalism, we implement these restrictions by applying an additional projector $P_{\mathbf{\Sigma}}$ to our physical states $\Pket \in \mathcal{H}_{\mathrm{phys}}$. This yields a ``foliated'' physical state $\dket{\Psi_\mathbf{\Sigma}} \equiv P_{\mathbf{\Sigma}}\Pket$, analogous to choosing a classical spacetime foliation $\mathbf{\Sigma}\equiv \{\Sigma_t\}_{t\in \mathbb{R}}$. 

Because each leaf $\Sigma_{\tau_A}$ intersects the worldlines of the other clocks exactly once, the choice of foliation establishes a one-to-one correspondence between the temporal coordinates of all clocks. That is, for any choice of coordinate system $\{x^\mu: \mathcal{M} \longrightarrow \mathbb{R}^4:{\mu=0,1,2,3}\}$ (where the first coordinate $t\equiv x^0$ is timelike and the remaining $\{x^i\}_{i=1,2,3}$ are spacelike), the temporal coordinates of all other clocks $t_{J\neq A}$ can be expressed as functions of the temporal coordinate of reference clock $A$, such that $t_J=t_J(t_A)$. Analogously, our quantum projection 

\begin{align}
    P_{\mathbf{\Sigma}} \equiv \int dt \ketbra{t}{t},
\end{align}
with $\ket{t}$  defined as
\begin{align}\label{Psigma}
    \ket{t} &\equiv \bigotimes_{I=1}^N \ket{t_I=t} \nonumber \\
    &= \int \biggl[\prod_{I=1}^{N-1} dt_I \delta(t_I-t_{I+1}) \biggl]\delta(t-t_1)\ket{t_1,\dots t_N},
\end{align}
enforces that the temporal coordinates of all clocks are sharply correlated, or entangled, with one another

Given a foliation $\mathbf{\Sigma}$, we can now define a global conditional time evolution by selecting a fiducial clock $I$ and expressing our foliated physical state $\dket{\Psi_{\mathbf{\Sigma}}}$ as
\begin{equation}
    \dket{\Psi_{\mathbf{\Sigma}}} = \int d\tau_I\ket{\tau_I} \ket{\Psi'_{\mathbf{\Sigma}}(\tau_I)}, \label{global TE}
\end{equation}
where
\begin{equation}
    \ket{\Psi'_{\mathbf{\Sigma}}(\tau_I)} = \int \Biggl[\bigotimes_{J\neq I} d\tau_J\ket{\tau_J} \Biggr]
    \ket{\psi_{\mathbf{\Sigma}}(\tau_1,\dots, \tau_N)}, \label{global TEb}
\end{equation}
and
\begin{equation}
    \ket{\psi_{\mathbf{\Sigma}}(\tau_1,\dots, \tau_N)} = P_{\mathbf{\Sigma}} \bigotimes_{J=1}^N \ket{\psi_J(\tau_J)}.
\end{equation}

\section{Foliation constraints and Global Unitarity}
\label{unitarity}

Let us now discuss the issue of unitarity for such globally conditioned states. For this purpose, we must carefully consider how we define the inner product in the physical Hilbert space of our constrained theory. As it is well known in the literature on quantization of constrained systems  \cite{PN1, PN2, flaminiaSTQRFs, trinity, trinity2, IQC}), when $\mathcal{H}_{phys}$ is defined as an improper subspace of $\mathcal{H}_{kin}$, corresponding to states with eigenvalues in the continuous spectrum of an operator $\mathcal{A}$ (or a set of operators $\{\mathcal{A}_I\}_{I=1,...N}$), then the states $\Pket \in \mathcal{H}_{phys}$ will not be normalizable in the inner product of $\mathcal{H}_{kin}$. As a result, a new inner product must be defined in $\mathcal{H}_{phys}$ to render it a legitimate Hilbert space. In the case of a single clock, with a single local Hamiltonian constraint, the definition of the inner product in $\mathcal{H}_{phys}$ is simply

\begin{align}
    \dbraket{\Psi_1|\Psi_2}_{phys} \equiv {\color{white}.}_S\!\braket{\psi_1(\tau)|\psi_2(\tau)}_{\!S} \label{CIP}
\end{align}
We note that this inner product is independent of $\tau$ due to the unitarity of the local proper-time evolution in $S$. 

In contrast, if we were computing the norm of the state with the kinematical inner product for $\Pket \in \mathcal{H}_{phys}$ we would have

\begin{align}
    \dbraket{\Psi|\Psi}_{kin} &\equiv \int d\tau'd\tau \braket{\tau'|\tau} \braket{\psi(\tau')|\psi(\tau)} \nonumber \\
    &= \nu^{-1}\int d\tau \braket{\tau|\tau}\braket{\psi(\tau)|\psi(\tau)}.  \label{KIP0}
\end{align}
In the above equation, we have used the identity $$\nu\int d\tau'\Delta(\tau-\tau')\chi(\tau')=\chi(\tau),$$ with $'\Delta(\tau-\tau')\equiv \braket{\tau'|\tau}, $ valid for any function $\chi(\tau)$, which follows from  Eq.~(\ref{comprel}). As a result, the norm of the state diverges as\footnote{If the inner Hamiltonian $H_C$ is discrete and bounded then the $\tau$ domain will be compact and the kinematical inner product will differ from the physical one only by a finite factor.} 
\begin{align}
    \dbraket{\Psi|\Psi}_{kin} = \nu\int d\tau \Delta(0)= +\infty.  \label{KIP}
\end{align}

For a system with two clocks (the generalization to $N>2$ clocks is straightforward) the norm of a (separable) state $\Pket = \dket{\Psi_1}\otimes\dket{\Psi_2} \in \mathcal{H}_{phys}$ prior to any foliation projection reads

\begin{align}
    \dbraket{\Psi|\Psi}_{phys} &= \dbraket{\Psi_1|\Psi_1}_{phys}\dbraket{\Psi_2|\Psi_2}_{phys} \nonumber \\
    &\equiv \braket{\psi_1(\tau_1)|\psi_1(\tau_1)}\braket{\psi_2(\tau_2)|\psi_2(\tau_2)} \nonumber \\
    &=1, \label{UAI}
\end{align}
where the physical inner product suppresses both the $\tau_1$ and the $\tau_2$ integrations. Formally, one can still pick a fiducial clock $I\in\{1,2\}$ and define a ``global time evolution'' analogous to Eq.~\eqref{global TE} prior to any choice of foliation. For instance, by picking clock 1 as a reference would yield

\begin{align}
    \dket{\Psi} 
     &=\int d\tau_1\ket{\tau_1} \ket{\Psi'(\tau_1)} \nonumber \\
     &= \int d\tau_1\ket{\tau_1} \biggl[ \int d\tau_2 \,d^4x_1 d^4x_2 \ket{\tau_2} \ket{\psi_1(\tau_1)}\ket{\psi_2(\tau_2)} \biggl].
\end{align}
Note, however, that this ``global evolution'' is devoid of any physical meaning, as $\tau_1$ and $\tau_2$ remain completely uncorrelated.

Now, if we were to evaluate global unitarity for the evolution of nonfoliated conditional states $\ket{\Psi'(\tau_1)}$ by simply using the inner product induced from the one in $\mathcal{H}_{phys}$ in Eq.~\eqref{UAI} one would trivially obtain 

\begin{align}
    \braket{\Psi'(\tau_1)|\Psi'(\tau_1)} \equiv \braket{{\psi_1}(\tau_1)|\psi_1(\tau_1)}\braket{\psi_2(\tau_2)|\psi_2(\tau_2)} = 1. \label{CSIP}
\end{align}
Note that for this conditional state, although the second equality  of Eq.~\eqref{CSIP} is symmetric with respect to $\tau_1$ and $\tau_2$, the value of $\tau_1$ is held fixed (as dictated by the left-hand side of the first equality). In contrast, $\tau_2$ remains arbitrary, and we suppress the integration over $\tau_2$ to preserve the finiteness of the physical inner product in $\mathcal{H}_{phys}$. However, applying a foliation projection $P_\Sigma$ projects the system onto yet another improper subspace associated with the external temporal coordinates, forcing the eigenvalue of the continuous time-difference operator $T_1-T_2 \equiv X^0_1-X^0_2$ to vanish. Consequently, evaluating the norm of the foliated conditional state $\ket{\Psi'_\Sigma(\tau_1)}$ requires redefining the inner product. Rather than suppressing the $\tau_2$ integration, we suppress the integration over $\Delta t$ 
\begin{widetext}
\begin{align}
    \braket{{\Psi'}_\Sigma(\tau_1)|{\Phi'}_\Sigma(\tau_1)} &\equiv \int d\tau_2'd\tau_2 \braket{\tau_2'|\tau_2} \braket{{\psi}_\Sigma(\tau_1,\tau_2')|{\phi}_\Sigma(\tau_1,\tau_2)} = \nu^{-1}\int d\tau_2 \braket{{\psi}_\Sigma(\tau_1,\tau_2)|{\phi}_\Sigma(\tau_1,\tau_2)}, \label{FIP}
\end{align}
where $\ket{{\psi}_\Sigma(\tau_1,\tau_2)}\equiv P_{\mathbf{\Sigma}}\ket{\psi_1(\tau_1)} \ket{\psi_2(\tau_2)}$ and $\ket{{\phi}_\Sigma(\tau_1,\tau_2)}\equiv P_{\mathbf{\Sigma}}\ket{\phi_1(\tau_1)} \ket{\phi_2(\tau_2)}$. This is the definition used in \cite{dudu} when taking the partial trace of $\rho= \ketbra{\Psi'_\Sigma(\tau_1)}{\Psi'_\Sigma(\tau_1)}$ to compute the conditional two-time density matrix $\rho_{\tau_2|\tau_1}$. 

However, unlike the unfoliated case \eqref{CSIP}, it is not trivial to determine whether the global foliated $\tau_1$ evolution will remain unitary with respect to Eq.~\eqref{FIP} just from the local unitarity of each clock. In order to verify whether global unitarity still holds, let us compare both the foliated and unfoliated expressions for the norm of the state expanded in the real space coordinate basis $\{\ket{x_1,x_2}\}$ which diagonalizes $P_\Sigma$. The unfoliated norm reads
    
\begin{align}
    \braket{\Psi'(\tau_1)|\Psi'(\tau_1)} = \biggl(\int dt_1d^3\mathbf{x}_1 |\psi_1(t_1,\mathbf{x}_1;\tau_1)|^2 \biggl) \biggl( \int dt_2d^3\mathbf{x}_2 |\psi_2(t_2,\mathbf{x}_2;\tau_2)|^2\biggl) = 1,
\end{align}
whereas the foliated one is
\begin{align}
    \braket{\Psi'_\Sigma(\tau_1)|\Psi'_\Sigma(\tau_1)} = \nu^{-1}\int d\tau_2 \,dt\, d^3\mathbf{x}_1d^3\mathbf{x}_2 |\psi_1(t,\mathbf{x}_1;\tau_1)|^2 |\psi_2(t,\mathbf{x}_2;\tau_2)|^2 . \label{FIP2}
\end{align}
\end{widetext}
In Eq.~(\ref{FIP2}), we have suppressed a $\Delta t$ integral, as the coordinate times are only integrated at equal time $t_1=t_2=t$, and introduced a $\tau_2$ integration. This procedure reflects a crucial feature of the foliation constraints: they enforce temporal correlations between the two clocks (the integral can no longer be separated in a mere product between clock 1 and clock 2) while retaining the proper time reading $\tau_2$ as a dynamical d.o.f. to be evaluated conditioned on the time reading $\tau_1$ of the reference clock. Equation \eqref{FIP2} is evidently asymmetric between clocks 1 and 2, as clock 1 is being used as a (temporal) reference frame to evaluate the evolution of the remaining d.o.f. .

Using Eq.~\eqref{FIP2}, we can now analyze the unitarity of the global $\tau_1$-conditioned evolution with respect to our foliated inner product. This translates to verifying whether the RHS of Eq.~\eqref{FIP2} is independent of $\tau_1$. To this end, let us define
\begin{align}
    \Xi(t) \equiv {\nu^{-1}} \int d\tau_2 \, d^3\mathbf{x}_2 |\psi_2(t, \mathbf{x}_2;\tau_2)|^2, \label{Xi(t) def}
\end{align}
which allows us to recast Eq.~\eqref{FIP2} as
\begin{align}
    \braket{\Psi'_\Sigma(\tau_1)|\Psi'_\Sigma(\tau_1)} = \int dt\, d^3\mathbf{x}_1 |\psi_1(t,\mathbf{x}_1;\tau_1)|^2 \,\Xi(t).
\end{align}
Thus, a sufficient condition for global unitarity is that $\Xi(t) = \text{const.}$ To investigate when this condition is satisfied, we first consider a free clock and subsequently analyze a clock subject to an external field. 

First, for a free clock, recall that the local Hamiltonian constraint $H_{\text{free}}^{(-)}$ depends only on the momenta $P^\mu$. Hence, using Eqs.~\eqref{H-} and \eqref{H=C+S}, we can write $H_S=\sqrt{P^2}-m\equiv g(P)$. This implies that the proper-time evolution of the internal d.o.f. of each clock decomposes diagonally in the momentum basis as
\begin{align}
    \ket{\psi(\tau)} = e^{-ig(P)\tau}\ket{\psi} = \int d^4p \,\psi(p)e^{-ig(p)\tau}\ket{p}.
\end{align}
Using the Fourier transform to compute $\psi(t,\mathbf{x};\tau)$, we  obtain
\begin{widetext}
\begin{align}
     \Xi(t) = \int d^3\mathbf{x}d\tau |\psi(t,\mathbf{x};\tau)|^2 = \int d^4p \,d^4p' \psi^*(p')\psi(p) e^{i(p_0-p'_0)t} \delta\bigl(g(p)-g(p')\bigl)\delta^3(\mathbf{p}-\mathbf{p'}). \label{Xi(t) momentum rep}
\end{align}
Our constraints restrict the wavefunctions to have timelike support, $\operatorname{supp}(\psi(p)) \subset \{p \in \mathbb{R}^4 \mid p^2>0\}$ \cite{dudu}. Hence, by further restricting ourselves to positive-energy solutions, $\operatorname{supp}(\psi(p)) \subset \{p \in \mathbb{R}^4 \mid p^0>0\}$ (a condition satisfied by all physical solutions employed here), we obtain
    \begin{align}
    \psi(p)\psi^*(p') \delta\bigl(g(p)-g(p')\bigr)\delta^3(\mathbf{p}-\mathbf{p'}) 
    =  \psi(p)\psi^*(p') \frac{\sqrt{p^2}}{p_0}\delta\bigl(p_0-p'_0\bigr)\delta^3(\mathbf{p}-\mathbf{p'}), \label{delta E delta p}
\end{align}
\end{widetext}
and thus 
\begin{align}
    \Xi(t) = \int d^4p \frac{\sqrt{p^2}}{p_0} |\psi(p)|^2 = \text{const.} \label{Xi(t) = cte (exact)}
\end{align}
We note that this would also be the case had we considered purely negative-energy solutions.

Next, we consider a clock interacting with a nontrivial external field as in Eq.~\eqref{H(-) EM}. In this scenario, $H_S$ is no longer solely a function $g(P)$ of the momenta. Nevertheless, if the external field is stationary with respect to some Killing field in some region of Minkowski spacetime, one can choose an appropriate coordinate system where $[H_S,P_0]=0$. This allows us to find a basis that simultaneously diagonalizes $H_S$ and $P_0$. Let us denote such a basis by $\{\ket{\lambda}|\lambda\in \mathcal{J}\}$, where $\lambda=(p_0;\vec{\lambda})$ encodes four quantum numbers in the set $\mathcal{J}$. We then have
\begin{align}\label{eigenlambda}
    P_0\ket{\lambda} = p_0\ket{\lambda}, \qquad H_S \ket{\lambda} = E(\lambda)\ket{\lambda},
\end{align}
which allows us to expand any conditional state $\ket{\psi} \in \mathcal{H}_S$ as
\begin{align}\label{psilambda}
    \ket{\psi} = \int d\mu(\lambda) \braket{\lambda|\psi}\, \ket{\lambda},
\end{align}
with $d\mu(\lambda)$ being a suitable measure on $\mathcal{J}.$ For example, for free clocks, $\lambda=(p_0,\mathbf{p})$, with
\begin{align}
    E(\lambda) = \sqrt{p_0^2-\mathbf{p}^2}-m, \quad \int d\mu(\lambda) = \int \frac{d^4p}{(2\pi)^\frac{4}{2}},
\end{align}
whereas for clocks coupled to a uniform magnetic field, $\lambda= (p_0,p_z,n_r,n_l)$, with
\begin{align}
    &E(\lambda) = \sqrt{(p^0)^2 - (p_z)^2 - 2m\omega_c\Bigl(n_r + \frac{1}{2}\Bigr)} - m, \nonumber \\[4pt]
    &\int d\mu(\lambda) = \sum_{n_r,n_l}\int  \frac{dp_0dp_z}{(2\pi)^\frac{2}{2}}.
\end{align}

If we impose a foliation constraint $P_\Sigma$ that privileges the stationary coordinates of the field, we can expand $\Xi(t)$ as
\begin{widetext}
    \begin{align}
    \Xi(t) \equiv \int d^3\mathbf{x} \,d\tau\, |\psi(t,\mathbf{x};\tau)|^2 
    &= \int d\mu(\lambda) d\mu(\lambda')\braket{\psi_0|\lambda'}\braket{\lambda|\psi_0} \int d^3\mathbf{x} \,d\tau\, e^{-i\bigl(E(\lambda)-E(\lambda')\bigr)\tau}\frac{e^{-i(p_0-p_0')t}}{2\pi} \braket{\vec{\lambda'}|\mathbf{x}}\braket{\mathbf{x}|\vec{\lambda}}.   \label{Xi(t) = cte (stationary field0)}
\end{align}
By using that Eqs.~\eqref{eigenlambda} and~\eqref{psilambda} together with  $\braket{x|\lambda} = \braket{t|p_0}\braket{\mathbf{x}|\vec{\lambda}} = \frac{1}{\sqrt{2\pi}} e^{ip_0t}\braket{\mathbf{x}|\vec{\lambda}}$ we can write
 \begin{align}
    \Xi(t)
   = \int dp_0 dp_0' d\mu(\vec{\lambda})d\mu(\vec{\lambda'}) \braket{\psi_0|\lambda'}\braket{\lambda|\psi_0} \frac{e^{-i(p_0-p_0')t}}{2\pi} \delta\bigl( E(\lambda)-E(\lambda') \bigr) \delta(\vec{\lambda},\vec{\lambda'}) \label{Xi(t) = cte (stationary field1)}
\end{align}
Now, by assuming  the support of $\psi_0(\lambda) \equiv \braket{\lambda|\psi_0}$ covers only a single root of $E(\lambda)-E(\lambda')$ on the subspace $\vec{\lambda}=\vec{\lambda'}$ (namely at $\lambda=\lambda'$) we have
\begin{align}
    \psi(\lambda)\psi^*(\lambda') \delta\bigl( E(\lambda) - E(\lambda') \bigr) \delta(\vec{\lambda},\vec{\lambda'})= \psi(\lambda)\psi^*(\lambda') | \partial_{p_0}E(\lambda) |^{-1} \delta(p_0-p_0') \delta(\vec{\lambda},\vec{\lambda'}).
\end{align}
which yields
 \begin{align}
    \Xi(t)
   = \int d\mu(\lambda) | \partial_{p_0}E(\lambda) |^{-1} |\psi_0(\lambda)|^2 = \text{const.}  \label{Xi(t) = cte (stationary field)}
\end{align}
\end{widetext}

Thus, from Eqs.~\eqref{Xi(t) = cte (exact)} and~\eqref{Xi(t) = cte (stationary field)}, we conclude that the global conditioned time evolution is always unitary for a free clock, as well as for a clock subject to a stationary external field provided the chosen foliation is also stationary. In the more general case of nonstationary fields (or a nonstationary foliation $P_\Sigma$), guaranteeing global unitary evolution for arbitrary local dynamics requires a more detailed analysis.

\section{Applications}\label{applications}

Now that we have reviewed our formalism and presented an extension of its formal developments, we turn our attention to two novel applications. In our previous work \cite{dudu}, we have analyzed scenarios in which our clocks were prepared in quasiclassical states, either with a constant relative mean velocity or with constant but distinct mean accelerations. The reason to start with such scenarios was twofold: on the one hand, they are simple and can be solved analytically; on the other hand, they are the ones that most resemble classical states, with localized worldfunctions in spacetime resembling ``fuzzy'' worldlines. Hence, one would expect the system behavior to be close to its classical counterpart. Indeed, the time dilation profiles found, quantified in the conditional density operator $$\rho_{\tau_2|\tau_1} \equiv \operatorname{Tr}_R\bigl\{\dket{\Psi'_\Sigma(\tau_1)}\!\dbra{\Psi'_\Sigma(\tau_1)}\bigl\},$$ 
where this partial trace $\Tr_R$ is taken over all the d.o.f. of our conditional state except for the  internal d.o.f. of clock $2$, peak at the expected classical time dilation values in these scenarios, while presenting (mostly Gaussian) coherent quantum fluctuations around the peak. 

However, such quasiclassical states form a very special subset of all possible states in our physical Hilbert space, and they miss the more distinctively “quantum” features prominent in more delocalized states. This motivates us to extend those scenarios by preparing our clocks in coherent superpositions of such quasiclassical states.  For such scenarios, there are two main questions that we investigate: {\bf (i)} whether or not one can observe quantum interference in the QTD profile, particularly for the conditional proper time probabilities appearing in the diagonal of $\rho_{\tau_2|\tau_1}$, and {\bf (ii)} whether we can find novel quantum coherences in $\rho_{\tau_2|\tau_1}$ beyond the (mostly Gaussian) ones appearing around the semiclassical peaks or if they are necessarily suppressed due to decoherence (e.g. in the CM d.o.f.).

\subsection{Superposition of Boosts}

For our first application, let us consider a pair of inertial clocks. Clock 1, which we shall pick as our reference clock, will still be prepared in a quasiclassical gaussian state 
\begin{align}
    \!\!  \psi_{1}(x^\mu_1;\tau_1) =N\, e^{imt_1} e^{-\frac{\Delta_0^2}{2}(t_1-\tau_1)^2} \bigl( \Delta^{\!\prime\, 2}(\tau_1) \bigl)^\frac{3}{2} e^{-\frac{\Delta^{\!\prime\, 2}(\tau_1)}{2}\mathbf{x}_1^2}, \label{psitau_1 de x}
\end{align}
\begin{figure}[H]
    \centering 
    \includegraphics[width=0.4\textwidth]{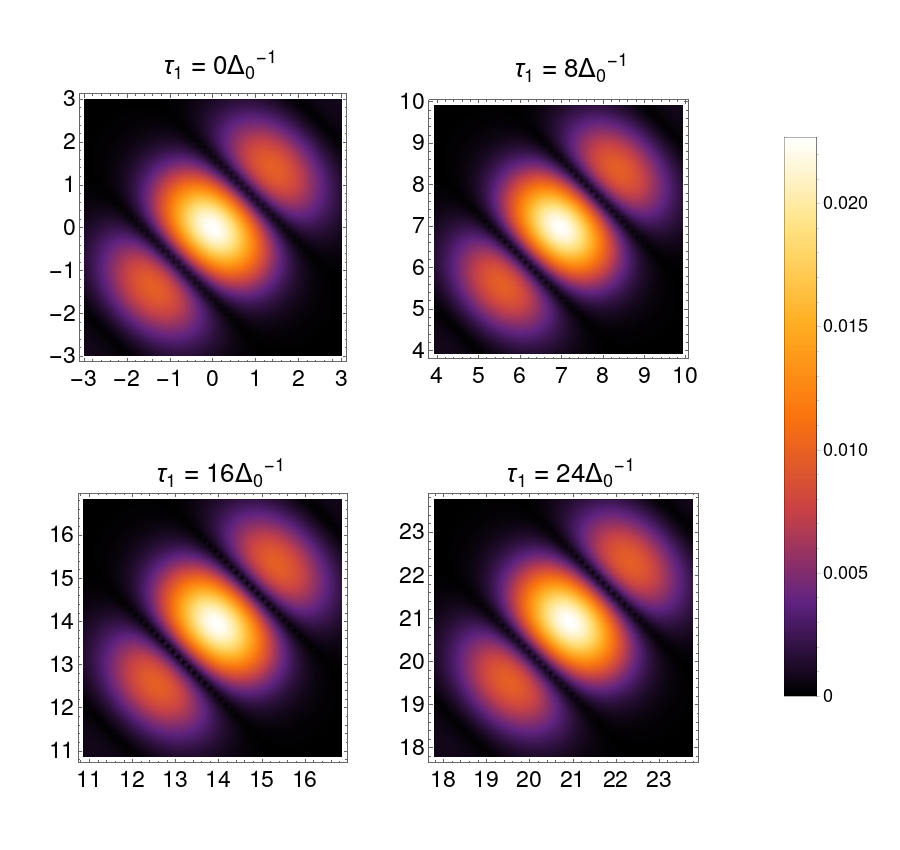}
    \caption{Plot of $|C_{\tau_1}( \tau_2', \tau_2'')|$, for different values of $\tau_1$, with $\tau_2'$ in the horizontal axis and $ \tau_2''$ in the vertical one. Here, we have used $v'=0.48$, $v''=0.5$ (and, thus, $\gamma' \!\approx\!\gamma'' \!\approx\! 1.15$), and $\Delta_2\!=\!\Delta_0\!=\!m/100$. As $ \tau_1$ grows, the main effect is that $|C_{\tau_1}(\tau_2',\tau_2'')|$ propagates forward in time, with its peak localized near the average time dilation $\tau_2',\tau_2'' \approx \tau_1/1.15$, while the form of this interference term remains practically unaltered.}
    \label{p21 time forward10}
\end{figure}
with null mean velocity in the global inertial reference frame $(t,{\bf x})$. Here we have defined
\begin{align}
    \Delta^{\!\prime\, 2}(\tau) \equiv \frac{\Delta^2}{1-i\Delta^2\tau/m},
\end{align}
with $\Delta_0$ and $\Delta$ being its initial spreads in energy and momentum, respectively. Clock 2, however, will now be prepared in a coherent superposition of two boosted Gaussians with two distinct mean velocities
\begin{align}
    \ket{\varphi_2(\tau_2)} 
    &= \ket{\psi^{\mathbf{v}'}_2(\tau_2)} + e^{i\phi}\ket{\psi^{\mathbf{v}''}_2(\tau_2)}, \label{sup boosts}
\end{align}
where
\begin{align}
    \ket{\psi^{\mathbf{v}'}_2(\tau_2)}
    = B(\mathbf{v}')\ket{\psi_2(\tau_2)},\hspace{0.2cm}\ket{\psi^{\mathbf{v}'' }_2(\tau_2)}
    &= B(\mathbf{v}'')\ket{\psi_2(\tau_2)},
\end{align}
Here, $\ket{\psi_2}$ is a fiducial Gaussian state at rest with respect to clock 1 [thus, $\psi_2(x;\tau)=\psi_1(x;\tau)$], $B(\mathbf{v})$ is a unitary that performs a boost with 3-velocity $\mathbf{v}$, and we choose both $\mathbf{v}'=v'\,\hat{\mathbf{x}}$ and $\mathbf{v}''=v''\,\hat{\mathbf{x}}$ to be parallel to the $x$-axis of our global inertial coordinate system. As a result

\begin{align}
    \braket{x_2|B(\mathbf{v})|\psi_2(\tau_2)} = N e^{im\gamma(t_2-vx_2)} e^{-\frac{\Delta_0^2}{2}\bigl[\gamma(t_2-vx_2)-\tau_2\bigl]^2} \nonumber  \\
    \times   \bigl( \Delta^{\!\prime\, 2}(\tau_2) \bigl)^{3/2} e^{-\frac{1}{2}\Delta^{\!\prime\, 2}(\tau_2)\mathbf{x}_{2\perp}^2}e^{-\frac{1}{2}\Delta^{\!\prime\, 2}(\tau_2)\gamma^2(x_2-vt_2) }, \label{psitau' de x}
\end{align}
with $\gamma=\left(1-v^2\right)^{-1/2}.$ By apply a foliation projector $P_\Sigma$ privileging the temporal coordinate $t$ in Eq.~(\ref{sup boosts}) we obtain, in the weakly relativistic limit $v',v'' \ll 1$, 

\begin{widetext}

\begin{align}
   & \ket{\Psi_\Sigma(\tau_1)} = \int d\tau_2 \ket{\tau_2} \int (d^3\mathbf{x}_1) (d^2\mathbf{x}_{2\perp}) \, dxdt \ket{\mathbf{x}_1}\ket{x,\mathbf{x}_{2\perp}} \ket{t_1\!=\!t,t_2\!=\!t}\bigl( \Delta^{\!\prime\, 2}(\tau_1) \bigl)^{3/2} e^{-\frac{1}{2}\Delta^{\!\prime\, 2}(\tau_1)\mathbf{x}_1^2} \bigl( \Delta^{\!\prime\, 2}(\tau_2) \bigl)^{3/2} e^{-\frac{1}{2}\Delta^{\!\prime\, 2}(\tau_2)\mathbf{x}_{2\perp}^2} \nonumber \\
 &  \times \mathcal{N} \biggl[\biggl( e^{imt} e^{im\gamma'(t-v'x)}  e^{-\frac{1}{2}\Delta^{\!\prime\, 2}(\tau_2)\gamma'^2(x-v't)^2}  
     e^{-\frac{\Delta_0^2}{2}(t-\tau_1)^2} e^{-\frac{\Delta_0^2}{2}\bigl[\gamma'(t-v'x) -\tau_2 \bigl]^2} \biggl) \nonumber\\ 
 &    +e^{i\phi}\biggl( e^{imt} e^{im\gamma''(t-v''x)}  e^{-\frac{1}{2}\Delta^{\!\prime\, 2}(\tau_2)\gamma''^2(x-v''t)^2} 
     e^{-\frac{\Delta_0^2}{2}(t-\tau_1)^2} e^{-\frac{\Delta_0^2}{2}\bigl[\gamma''(t-v''x) -\tau_2 \bigl]^2} \biggl)\biggl], \label{cond state sup boosts}
\end{align}
where $\mathcal{N}$ is a normalization constant. From Eq.~(\ref{cond state sup boosts}) we can compute our conditional two-time density operator yielding

\begin{align}
    \rho_{\tau_2|\tau_1} = \int d\tau_2' d\tau_2'' \ketbra{\tau_2'}{\tau_2''} \bigl[ D^{\bf v '}_{\tau_1}(\tau_2',\tau_2'') + D^{\bf v ''}_{\tau_1}(\tau_2',\tau_2'') + e^{-i\phi}I_{\tau_1}(\tau_2',\tau_2'') + e^{i\phi}I^*_{\tau_1}(\tau_2'',\tau_2')  \bigl],  \label{direct and cross}
\end{align}
where, $ D_{\tau_1}^{\bf v '}$ and $ D_{\tau_1}^{\bf v ''}$ represent the direct terms coming from each Gaussian (i.e. $\ketbra{\psi^{\bf v '}_2}{\psi^{\bf v '}_2}$ and $\ketbra{\psi^{\bf v ''}_2}{\psi^{{\bf v ''}}_2}$, respectively).  They were already computed in \cite{dudu} and are given by 
\begin{align}
    D^{\bf v }_{\tau_1}(\tau_2',\tau_2'') = \exp\biggl( -\xi^2\bigl[ \tilde{\Delta}^2(\tau_2'-\tau_2'')^2 + 2\gamma^2\Delta^2\bigl( (\Delta\tau_2^{\prime})^2 + (\Delta\tau_2^{\prime\prime})^2   \bigl)  \bigl] \biggl), \label{dir-boosts}
\end{align}
where
\end{widetext}
\begin{eqnarray}
&&\Delta\tau_2 \equiv \tau_2- \tau_1/\gamma \\
 &&   \Delta^2 \equiv \frac{1}{2}\bigl( \Delta^{\!\prime\,2}(\tau_2') + \Delta^{\!\prime\,2}(\tau_2'') \bigl), \\
   &&  \tilde{\Delta}^2 \equiv \Delta^2 + (\gamma v \Delta_0)^2, \\
 &  & \xi^2 \equiv \frac{\Delta_0^2}{(1+\gamma^2)\Delta^2 + \gamma^2v^2\Delta_0^2} = \frac{\Delta_0^2}{ \tilde{\Delta}^2 + \gamma^2\Delta^2}.
\end{eqnarray}
As discussed in \cite{dudu}, these terms are a product of Gaussian factors for the populations and coherences. For the populations $\tau_2'=\tau_2''=\tau_2$, the Gaussians are centered precisely at the mean classical time dilation, $\tau_2=\tau_1/\gamma'$ and $\tau_2=\tau_1/\gamma''$ for $ D_{\tau_1}^{\bf v '}$ and $ D_{\tau_1}^{\bf v ''}$, respectively. For the coherences, they have an additional off-diagonal Gaussian factor ensuring their decay as the time difference $|\tau_2'-\tau_2''|$ grows.

More interesting to us will be the cross term 
\begin{figure}[H]
    \centering \hspace{0.1\linewidth}
    \includegraphics[width=0.9\linewidth]{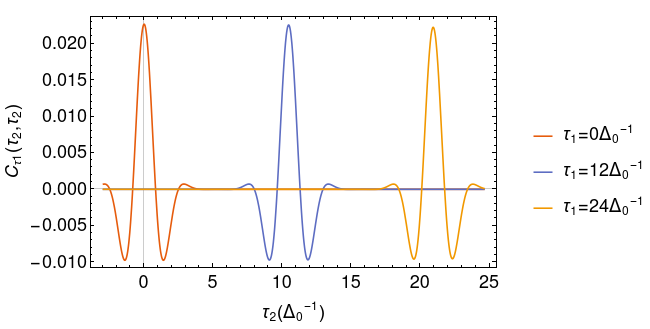}
    \caption{Plot of $C_{\tau_1}(\tau_2,\tau_2)$ for different values of the reference time $\tau_1$. Here, we use $v'=0.48$, $v''=0.5$ (and, thus, $\gamma' \!\approx\!\gamma''\approx 1.15$), and $\Delta_2\!=\!\Delta_0\!=\!m/100$. As $ \tau_1$ grows, the main effect is that $C_{\tau_1}(\tau_2',\tau_2'')$ propagates forward in time, with its peak localized near the average time dilation $\tau_2 \approx \tau_1/1.15$, while the form of this interference term remains practically unaltered.}
    \label{p21 diag time forward53}
\end{figure}
\begin{widetext}
\begin{align}
     I_{\tau_1}(\tau_2',\tau_2'') &= \int dtdx \exp\biggl\{-im\bigl(\gamma'(t-v'x)-\gamma''(t-v''x)\bigl) -\frac{\Delta_2^2}{2}\bigl[\gamma'^2(x-v't)^2+ \gamma''^2(x-v''t)^2 \bigl] \nonumber \\
    & \qquad\qquad\qquad\qquad\qquad +\frac{\Delta_0^2}{2} \bigl[2(t-\tau_1)^2+(\gamma'(t-v'x)-\tau_2')^2+ (\gamma''(t-v''x)-\tau_2'')^2 \bigl] \biggl\}   \label{I0}
\end{align}
between  $\ket{\psi^{\bf v '}_2}$ and $\ket{\psi^{\bf v ''}_2}$. They are precisely the ones that are sensitive to the relative phase $\phi$ in our superposition of boosts in Eq.~\eqref{sup boosts} and could produce interference, reflected either in the conditional proper-time probabilities $P(\tau_2|\tau_1)$ for our QTD, or in their coherences. 

\end{widetext}

Let us note that Eq.~(\ref{I0}) be put in the Gaussian form

\begin{align}
     I_{\tau_1}(\tau_2',\tau_2'') 
    &= \int d^2x \exp\Bigl\{ -\frac{1}{2}A_{\mu\nu}x_\parallel^\mu x_\parallel^\nu  + b_\mu x_\parallel^\mu + c \Bigl\},
\end{align}
with $x_\parallel^\mu=(t,x)$,
\begin{align*}
    A_{tt} &= \Delta_0^2(2+\gamma'^2+\gamma''^2) + \Delta_2^2(\gamma'^2v'^2+\gamma''^2v''^2), \nonumber \\
    A_{tx} &= A_{xt} = -(\Delta_0^2 + \Delta_2^2)(\gamma'^2v'+\gamma''^2v''), \nonumber \\
    A_{xx} &= \Delta_0^2(\gamma'^2v'^2+\gamma''^2v''^2) + \Delta_2^2(\gamma'^2+\gamma''^2), \\[4pt]
    b_t &= \Delta_0^2 (2\tau_1 + \gamma'\tau_2' + \gamma''\tau_2'') - im(\gamma'-\gamma''), \nonumber \\
    b_x &= -\Delta_0^2 (\gamma' v' \tau_2' + \gamma'' v'' \tau_2'') + im(\gamma' v' - \gamma'' v''),\\[4pt]
    c &= -\frac{\Delta_0^2}{2}(2\tau_1^2 + \tau_2'^2 + \tau_2''^2).
\end{align*}

We can perform this Gaussian integral exactly, obtaining
\begin{align}
    I_{\tau_1}(\tau_2',\tau_2'') = \frac{2\pi}{\sqrt{\det A}} \exp\Bigl\{ \frac{1}{2}(A^{-1})^{\mu\nu}b_\mu b_\nu +c \Bigl\}, \label{int-boosts 2}
\end{align}
where $A^{-1}$ denotes its inverse matrix. One analytical feature that can be easily seen to hold in \eqref{int-boosts 2} is that, just like the direct terms \eqref{dir-boosts}, the cross terms also have a bilinear dependence in the proper times $(\tau_1,\tau_2',\tau_2'')$ in their exponent, yielding additional Gaussian contributions. 

The full analytic expression for the exponent in terms of the proper times $\tau_1$, $\tau_2'$, $\tau_2''$, and of the remaining parameters of our Gaussians is very cumbersome and thus, not quite illuminating on the form of the QTD codified in $\rho_{\tau_2|\tau_1}$. To analyze these terms more quantitatively, both for the conditional time dilation probabilities $P(\tau_2|\tau_1)$, codified in the diagonal terms ($\tau_2'=\tau_2''=\tau_2$) of $\rho_{\tau_2|\tau_1}$, and for its coherences, codified in its off-diagonal terms ($\tau_2'\neq\tau_2''$), we shall evaluate this expression numerically.

For the weakly relativistic regime that we are considering, we should take $v',v'' \ll 1$ and $\Delta_0 , \Delta_2 \ll m$ \cite{dudu}. Thus, we have fast oscillatory time scale $\Delta\tau \sim \mathcal{O}(m^{-1})$ associated to the inverse mass, and longer spacetime localization scale $\Delta \tau \sim \mathcal{O}(\Delta_0^{-1})$ associated to the worldfunctions of our clocks\footnote{We take our wavepackets to have a comparable width in spatial and temporal directions $\Delta_0 \sim \Delta_2$.}. For numerical convenience, we will parametrize our proper time variables $(\tau_1,\tau_2',\tau_2'')$ in terms of the long timescale $\Delta_0^{-1}$. We shall focus on studying some properties of the total cross term
\begin{align}
    C_{\tau_1}(\tau_2',\tau_2'') \equiv e^{-i\phi}I_{\tau_1}(\tau_2',\tau_2'') + e^{i\phi}I^*_{\tau_1}(\tau_2'',\tau_2').
\end{align}

\begin{figure}[H]
    \centering \hspace{0.1\linewidth}
    \includegraphics[width=0.95\linewidth]{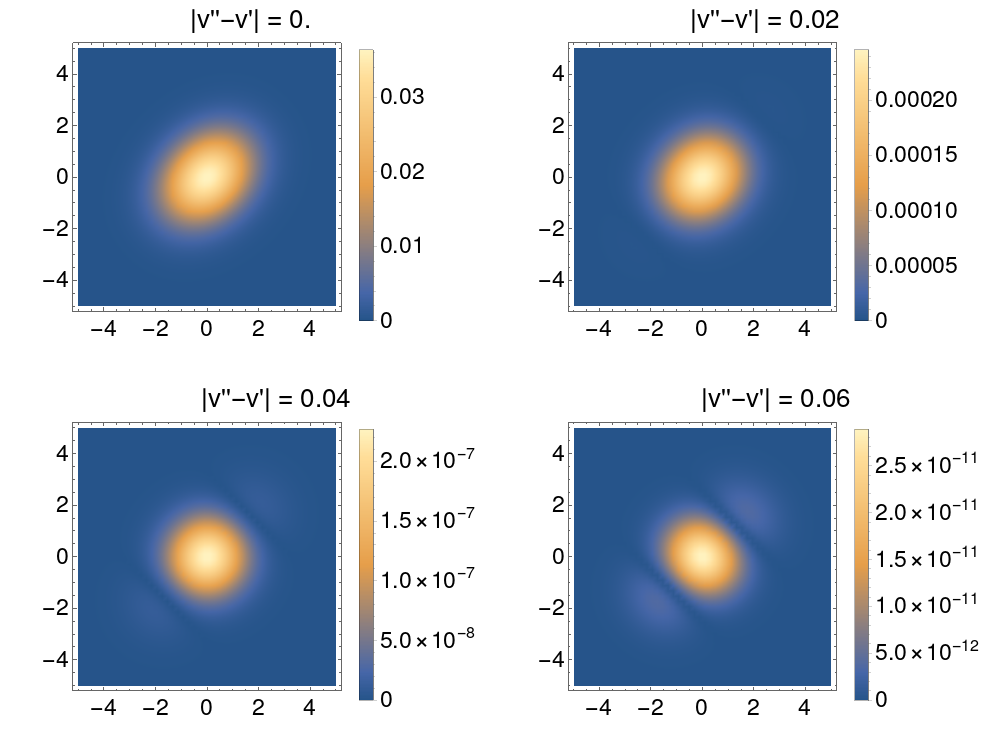}
    \caption{Interference amplitudes for the cross term $C(\tau_2',\tau_2'')$ at the peak interference conditional time -- $\tau_1=0$, when the peak of time dilation of both branches of $\ket{\varphi_2}$ coincide: $\tau_1/\gamma'=\tau_1/\gamma''=0$ -- for different values of relative velocities $v'$ and $v''$. Concretely, we fixed $v'=0.1$ and considered $v''=\{0.1,0.12,0.14,0.16\}$. Note that the cross term amplitudes are strongly suppressed as the velocity difference $|v''-v'|$ grows apart, essentially due to decoherence in the c.o.m. d.o.f as the branches $\ket{\psi_2'}$ and $\ket{\psi_2''}$ become increasingly orthogonal. }
    \label{v'' decay (DP)}
\end{figure}

\begin{figure}[H]
    \centering \hspace{0.1\linewidth}
    \includegraphics[width=0.95\linewidth]{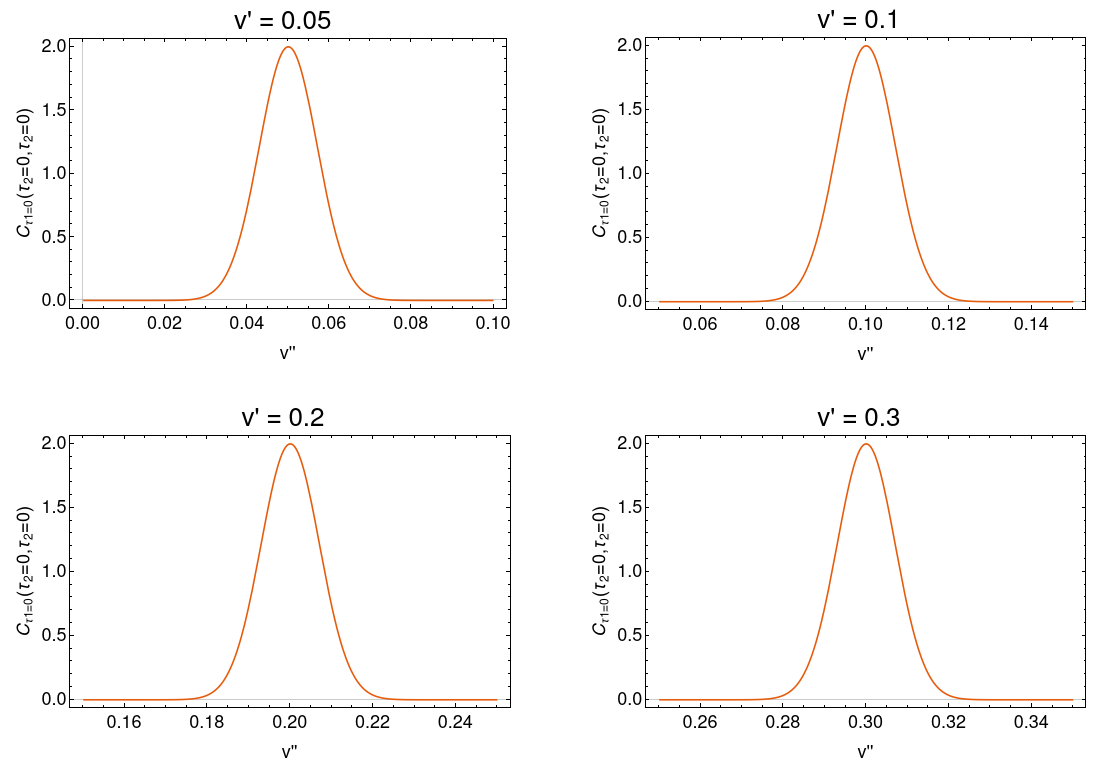}
    \caption{Peak of interference amplitudes for different values of relative velocities $v'$ and $v''$, plotted in a linear scale. Here, we considered $v'=\{0.05,0.1,0.2,0.3\}$ and spanned $v'' \in [v'-0.5,v'+0.5]$. The cross term amplitudes are strongly suppressed as the velocity difference $|v''-v'|$ grows apart, essentially due to decoherence in the c.o.m. d.o.f as the branches $\ket{\psi_2'}$ and $\ket{\psi_2''}$ become increasingly orthogonal.}
    \label{v'' decay (linear)}
\end{figure}

\begin{figure}[H]
    \centering \hspace{0.1\linewidth}
    \includegraphics[width=0.95\linewidth]{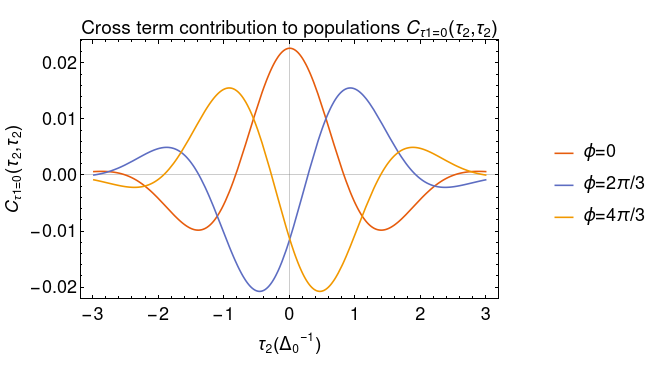}
    \caption{Diagonal interference pattern for different relative phases $\phi$ between the boosted states $\ket{\psi_2'}$ and $\ket{\psi_2''}$, with velocities $v'=0.48$ and $v''=0.5$, plotted at $\tau_1=0$. 3 values}
    \label{inertial phase plot 3f}
\end{figure}

 A first feature of $C_{\tau_1}$ that should be noted is that, like the direct terms, it remains localized near the classical peaks for time dilation:  $\tau_2',\tau_2'' \approx \tau_1/\gamma', \tau_1/\gamma''$, as can be seen in Fig.~\ref{p21 time forward10}. Such a behavior can also be seen in Fig.~\ref{p21 diag time forward53}, which  shows the diagonal contributions $C_{\tau_1}(\tau_2,\tau_2)$ for the same range of $\tau_1$ values. A second property that we point out is that the interference terms vanish as the superimposed boost velocities $(v',v'')$ grow apart, as can be seen in Fig.~\ref{v'' decay (DP)}. They are only relevant for $v' \approx v''$, when the wavepackets $\ket{\psi^{\bf v '}_2}$ and $\ket{\psi^{\bf v '' }_2}$ overlap significantly, either at equal or at different times, becoming suppressed as $\braket{\psi^{\bf v '}_2(\tau_2')|\psi^{\bf v '' }_2(\tau_2'')} \ll 1$. This behavior can also be seen in Fig.~\ref{v'' decay (linear)}, where we plot the amplitudes in the  peak of the interference profile,  $(\tau_1,\tau_2',\tau_2'')=(0,0,0)$, for different values of $v'$ and $v''$.  
 Let us now analyze how the relative phase $\phi$ influences the interference term profile. We will focus on the diagonal terms, which contribute the conditional probabilities $P(\tau_2|\tau_1)$ for time dilation, since the off-diagonal ones does not change significantly. As can be seen in Fig.~ \ref{inertial phase plot 3f}, the location of constructive and destructive interference loci change as we change $\phi$, which could be directly probed through measurements in the proper time observables.

\begin{figure}[H]
    \centering \hspace{0.1\linewidth}
    \includegraphics[width=0.95\linewidth]{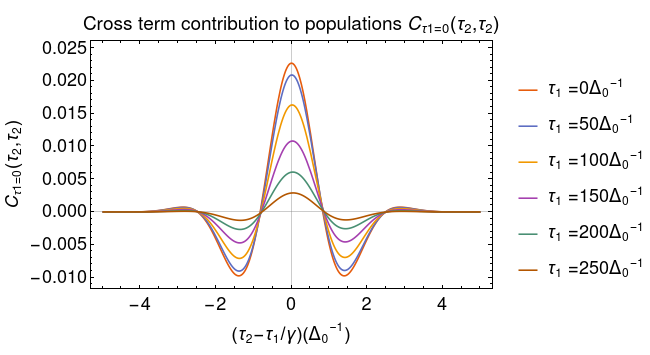}
    \caption{Diagonal proper time interference contributions plotted for several values of $\tau_1$. We see how for very high values $\tau_1 \gg \Delta_0^{-1}$ this contribution progressively decays. (Single plot.)}
    \label{tau1 decay diag 2}
\end{figure}

Finally, we note that the diagonal interference, even when present in early times, is actually transient. As time grows and there is no longer an overlap between the two superposed wave packets, the interference term freezes out and the relative phase becomes irrelevant for the proper time observable, {as can be seen in the decay of the the interference pattern in Figure \ref{tau1 decay diag 2}.}

\subsection{Superposition of Accelerations} \label{superpositions of accelerations}

Let us now turn our attention to the case of a pair of charged clocks in a uniform magnetic field $\mathbf{B}=B_0\hat{\mathbf{z}}$. Clock 1 is prepared prepared in a quasiclassical state parametrized by $\alpha_r\in \mathbb{C}$

\begin{align}
   \!\!\!\!\! 
\ket{\psi^{\alpha_r}\!(\tau_1)} =\mathcal{N}\! \biggl[ \!\int\! dt dz \!\ket{t,z} e^{iEt} e^{-\frac{\Delta_0'^2(\tau_1)}{2}\!\bigl[t - \bar{\gamma}\tau_1\bigl]^2}\! e^{-\frac{\Delta_z'^2(\tau_1)}{2}z^2} \biggl] \nonumber \\   
    \otimes \Ket{ \alpha_r e^{-i\omega_c\tau_1}, \alpha_l\!=\!0  }e^{i|\alpha_r|^2\omega_c\tau_1}, \label{mag clock 1}
\end{align}
with $\mathcal{N}$ being a normalization constant,
while clock 2 is prepared prepared in a superposition of two such quasiclassical states with parameters $\alpha_r'$ and $\alpha_r''$ as 
\begin{align}
    { \ket{\varphi(\tau_2)} = \ket{\psi^{\alpha_r'}(\tau_2)} + e^{i\phi}\ket{\psi^{\alpha_r''}(\tau_2)} } \label{mag clock 2}.
\end{align}
Here, 
\begin{align}
    \Delta_0'^2(\tau)=\frac{\Delta_0^2}{1-i\Delta_0^2\,\bar{v}^2\bar{\gamma}^2\tau/m}, \;
    \Delta_z'^2(\tau)= \frac{\Delta_z^2}{1-i\Delta_z^2\tau/m},
\end{align} 
with $\Delta_0$ $\Delta_z>0$ being the initial temporal and z-direction Gaussian spreads. The coherent transverse states $\ket{\alpha_r}$ describe quasiclassical circular motion with mean square energy $$\braket{H_\perp}_{\alpha_r}= 2|q|B_0(|\alpha_r|^2+1/2)$$
(see Ref.~\cite{dudu} for the detailed construction of such states). The states $ \ket{\psi_2^{\alpha_r'}}$ and $\ket{\psi_2^{\alpha_r''}}$ have the same form of $\ket{\psi_2^{\alpha_r}}$ in Eq. \eqref{mag clock 1}, but exchanging $\alpha_r$ for $\alpha_r'$ and $\alpha_r''$, respectively. This implies, in turn, that $E$ and $\bar{\gamma}=E/m$ are substituted by $E'$, $E''$, $\bar{\gamma}'$, and $\bar{\gamma}''$ in the respective terms.

To define the constrained global state, we choose an inertial global foliation $P_\Sigma$ adapted to the time coordinate $t$, in which the electromagnetic field reduces to the static magnetic field introduced above. The computation closely parallels that for the inertial clocks, and the conditional density operator $\rho_{\tau_2|\tau_1}$ takes the same form as in Eq.~\eqref{direct and cross}, now with direct and cross terms given by

\begin{widetext}
\begin{align}
    D_{\tau_1}(\tau_2',\tau_2'') = &\; e^{-\frac{\Delta_2^2}{2\tilde{\Delta}_0^2}  \Bigl[ \Delta_2^2\bar{\gamma}_2^2(\tau_2'-\tau_2'')^2 + 2 \Delta_1^2 \bigl( (\bar{\gamma}_2\tau_2'-\bar{\gamma}_1\tau_1)^2 + (\bar{\gamma}_2\tau_2''- \bar{\gamma}_1\tau_1)^2 \bigl) \Bigl]   } \nonumber \\
    &\quad\times e^{i|\alpha^2_{r}|^2\bigl[\omega_c(\tau_2'-\tau_2'')-\sin\bigl(\omega_c(\tau_2'-\tau_2'')\bigl)\bigl]}e^{|\alpha^2_{r}|^2\bigl[-1+ \cos\bigl(\omega_c(\tau_2'-\tau_2'')\bigl) \bigl]},  \label{direct mag}
\end{align}
and
\begin{align}
    I_{\tau_1}(\tau_2',\tau_2'') = \exp\biggl\{-\frac{\Delta_2^2}{2\tilde{\Delta}_0^2}\biggl[ \Delta_2^2(\bar{\gamma}_2'\tau_2'-\bar{\gamma}_2''\tau_2'')^2 +2\Delta_1^2 \bigl( (\bar{\gamma}_1\tau_1-\bar{\gamma}_2'\tau_2')^2+ (\bar{\gamma}_1\tau_1-\bar{\gamma}_2''\tau_2'')^2 \bigl) \biggl] \biggl\} \nonumber \\
    \times \exp\biggl\{\frac{i(E'-E'')}{4} \Bigl[ (\bar{\gamma}_1\tau_1-\bar{\gamma}_2'\tau_2')+ (\bar{\gamma}_1\tau_1-\bar{\gamma}_2''\tau_2'') \Bigl] \biggl\} \times e^{i\omega_c\bigl(|\alpha_r'|^2\tau_2'-|\alpha_r''|^2\tau_2''\bigl)} \nonumber \\
    \exp\Bigl\{ -\frac{1}{2}|\alpha_r'|^2 -\frac{1}{2}|\alpha_r'|^2 + |\alpha_r'\alpha_r''|\cos\bigl(\omega_c(\tau_2'-\tau_2'')+ \phi_2\bigl) + i\sin\bigl(\omega_c(\tau_2'-\tau_2'')+ \phi_2\bigl)\Bigl\}, \label{cross mag}
\end{align}
\end{widetext}
with $\omega_c=2|q|B_0$, $\Delta_1 \equiv \Delta'_0(\tau_1)$, $\Delta'_2 \equiv \Delta'_0(\tau'_2)$, $\Delta''_2 \equiv \Delta'_0(\tau''_2)$, $\Tilde{\Delta}_0 = 2\Delta_1 + \Delta'_2 + \Delta''_2$, and we have approximated $\Delta_2' \simeq \Delta_2'' \equiv \Delta_2$.
\begin{figure}[H]
    \centering 
    \includegraphics[width=0.85\linewidth]{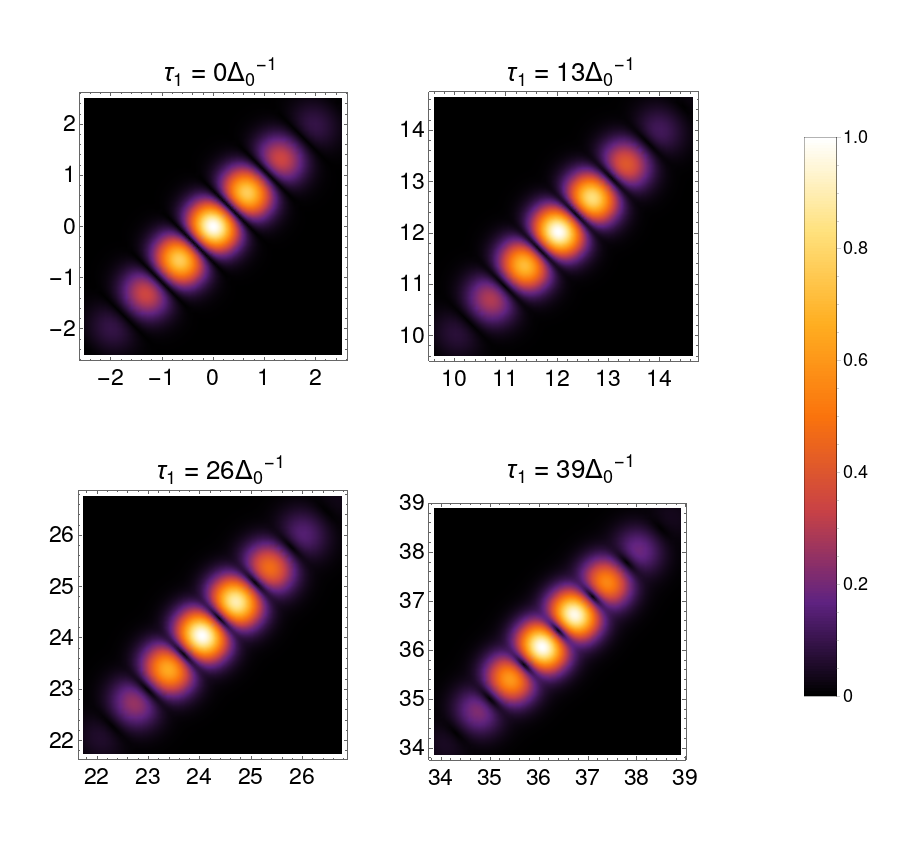}
     \caption{ Plot of $|C_{\tau_1}(\tau_2',\tau_2'')|$  for charged clocks in a uniform magnetic field. Here, we have $\tau_2'$ in the horizontal axis and $\tau_2''$ in the vertical one, and we have  plotted for different  values of $\tau_1$. We set $\alpha_r=0$, $\alpha_r'=\sqrt{12}$, $\alpha_r''=\sqrt{18}$, $\Delta_2=\Delta_0 = 2\omega_c = m/100$. Note that as $\tau_1\Delta_0$ grows, the leading order effect is that $C_{\tau_1}(\tau_2',\tau_2''))$ propagates forward in time,
     its peak remaining close to the diagonal near the average time dilation $\tau_2',\tau_2'' \approx 0.93 \times \tau_1$, while the form of this interference term oscillates within an envelope around this peak. }
     \label{p21 mag time forward 4a}
\end{figure}

\begin{figure}[H]
    \centering 
    \includegraphics[width=0.8\linewidth]{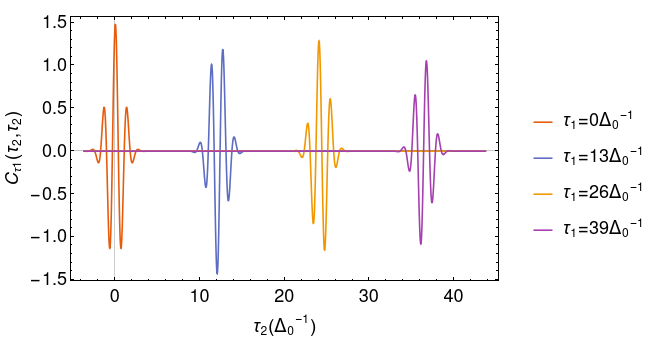}
     \caption{ Plot of the diagonal values of $C_{\tau_1}(\tau_2,\tau_2)$  for charged clocks in a uniform magnetic field for several values of the reference time $\tau_1$. We set $\alpha_r=0$, $\alpha_r'=\sqrt{12}$, $\alpha_r''=\sqrt{18}$, $\Delta_2=\Delta_0 = 2\omega_c = m/100$. Note that as $\tau_1\Delta_0$ grows, the leading order effect is that $C_{\tau_1}(\tau_2',\tau_2''))$ propagates forward in time,
     its peak remaining close to the diagonal near the average time dilation $\tau_2',\tau_2'' \approx 0.93 \times \tau_1$, while the form of this interference term oscillates within an envelope around this peak. Here, we can also see how the amplitude of this envelope starts to decay in the diagonal. }
     \label{p21 mag time forward 4}
\end{figure}

\begin{figure}[H]
    \centering 
    \includegraphics[width=0.95\linewidth]{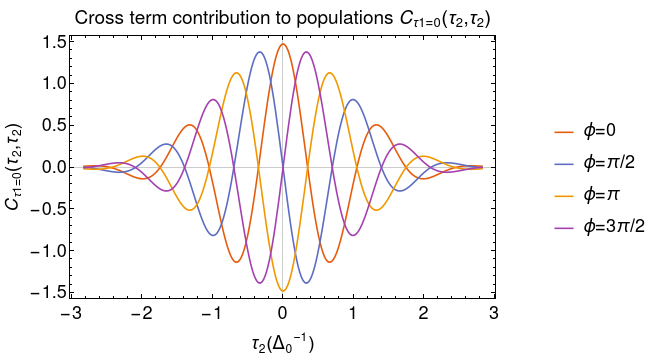} \caption{Diagonal interference pattern for different phases $\phi$, plotted with $\alpha_r'=\sqrt{12}, \alpha_r''=\sqrt{18}$. Varying $\phi$ in the coherent superposition changes the spots of constructive and destructive interference for conditional proper time measurements.}
    \label{magnetic phase plot}
\end{figure}

Let us first note that, once again, we find that the diagonal values of the direct terms, $D_{\tau_1}(\tau_2,\tau_2)$, peak exactly at the classical time-dilation values $\bar{\gamma}_2\tau_2=\bar{\gamma}_1\tau_1$ and decay with a Gaussian profile. Their coherences, however, display an additional feature: besides the Gaussian factor, their amplitude and phase are periodically modulated as functions of the time difference $\tau_2'-\tau_2''$. The coherences of the cross terms, $I_{\tau_1}(\tau_2',\tau_2'')$, show a similar modulation with the time difference. Their peak, however, generally lies off the diagonal: at $\bar{\gamma}_2'\tau_2' = \bar{\gamma}_2''\tau_2'' = \bar{\gamma}_1\tau_1$ for $I_{\tau_1}(\tau_2',\tau_2'')$, and at $\bar{\gamma}_2''\tau_2' = \bar{\gamma}_2'\tau_2'' = \bar{\gamma}_1\tau_1$ for $I^*_{\tau_1}(\tau_2'',\tau_2')$. As a result, direct proper-time interference effects in the conditional probabilities $P(\tau_2|\tau_1)$ are visible only at small times, $\tau_1\lesssim \Delta_1^{-1}$, when both peaks overlap near the main diagonal $\tau_2'=\tau_2''$. At later times, interference can only appear indirectly, through the coherences, and could be measured with a complementary observable such as the proper energy. As in the inertial case, the peaks of $C_{\tau_1}$ remain localized near the classical time-dilation values $\bar{\gamma}_2'\tau_2' \approx \bar{\gamma}_2''\tau_2'' \approx \bar{\gamma}_1\tau_1$. For small times and small values of $\bar{\gamma}$, these peaks overlap on the main diagonal, along which they propagate forward in time, as can be seen in Figs. \ref{p21 mag time forward 4a} and \ref{p21 mag time forward 4}. Second, these interference terms vanish as the superposed coherence numbers $\alpha_r'$ and $\alpha_r''$ move apart. They are relevant only for $\alpha_r' \simeq \alpha_r''$, when the wavepackets $ \ket{\psi_2^{\alpha_r'}}$ and $\ket{\psi_2^{\alpha_r''}}$ overlap significantly, at equal or different times. They are suppressed once $\braket{\psi^{\alpha_r'}_2(\tau_2')|\psi_2^{\alpha_r''}(\tau_2'')} \ll 1$. This is illustrated in Fig. \ref{alpha'' decay (linear)}. Third, the relative phase $\phi$ shapes the profile of the interference term, especially along the main diagonal, which gives the conditional probabilities $P(\tau_2|\tau_1)$ for time dilation. In Fig.~\ref{magnetic phase plot} we plot the cross-term contribution at $\tau_1=0$, the conditional time at which diagonal interference peaks. The plot shows how the regions of constructive and destructive interference shift as $\phi$ varies.

Finally, at late times, $\tau_1 \gg \Delta_0^{-1}$, the cross term drifts away from the main diagonal $\tau_2'=\tau_2''$ and no longer produces direct proper-time interference. In addition, this term is periodically suppressed and revived with frequency $\omega_c$, as the last line of Eq.~\eqref{cross mag} shows:

\begin{figure}[H]
    \centering \hspace{0.1\linewidth}
    \includegraphics[width=0.99\linewidth]{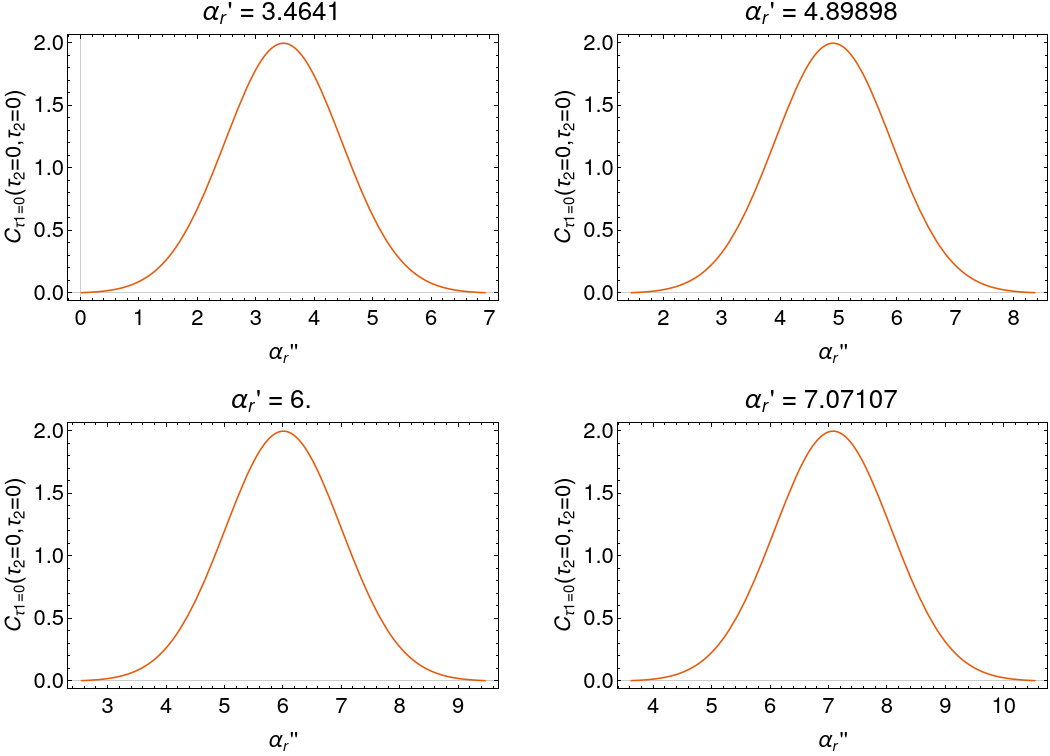}
    \caption{Peak of interference amplitudes for different values of accelerations in the superposition for clock 2, by taking different $\alpha_r'$ and $\alpha_r'$, plotted in a linear scale. Here, we considered $|\alpha_r'|\in\{\sqrt{12},\sqrt{24},\sqrt{36},\sqrt{48}\}$ and spanned $|\alpha_r''| \in [|\alpha_r'|-\sqrt{12},|\alpha_r'|+\sqrt{12}]$. Note that the cross term amplitudes are strongly suppressed as the difference $|\alpha_r''-\alpha_r'|$ grows apart, essentially due to decoherence in the c.o.m. d.o.f as the branches $\ket{\psi_2^{\alpha_r'}}$ and $\ket{\psi_2^{\alpha_r''}}$ become increasingly orthogonal.}
    \label{alpha'' decay (linear)}
\end{figure}

\begin{figure*}[t]
    \centering 
    \includegraphics[width=0.9\textwidth]{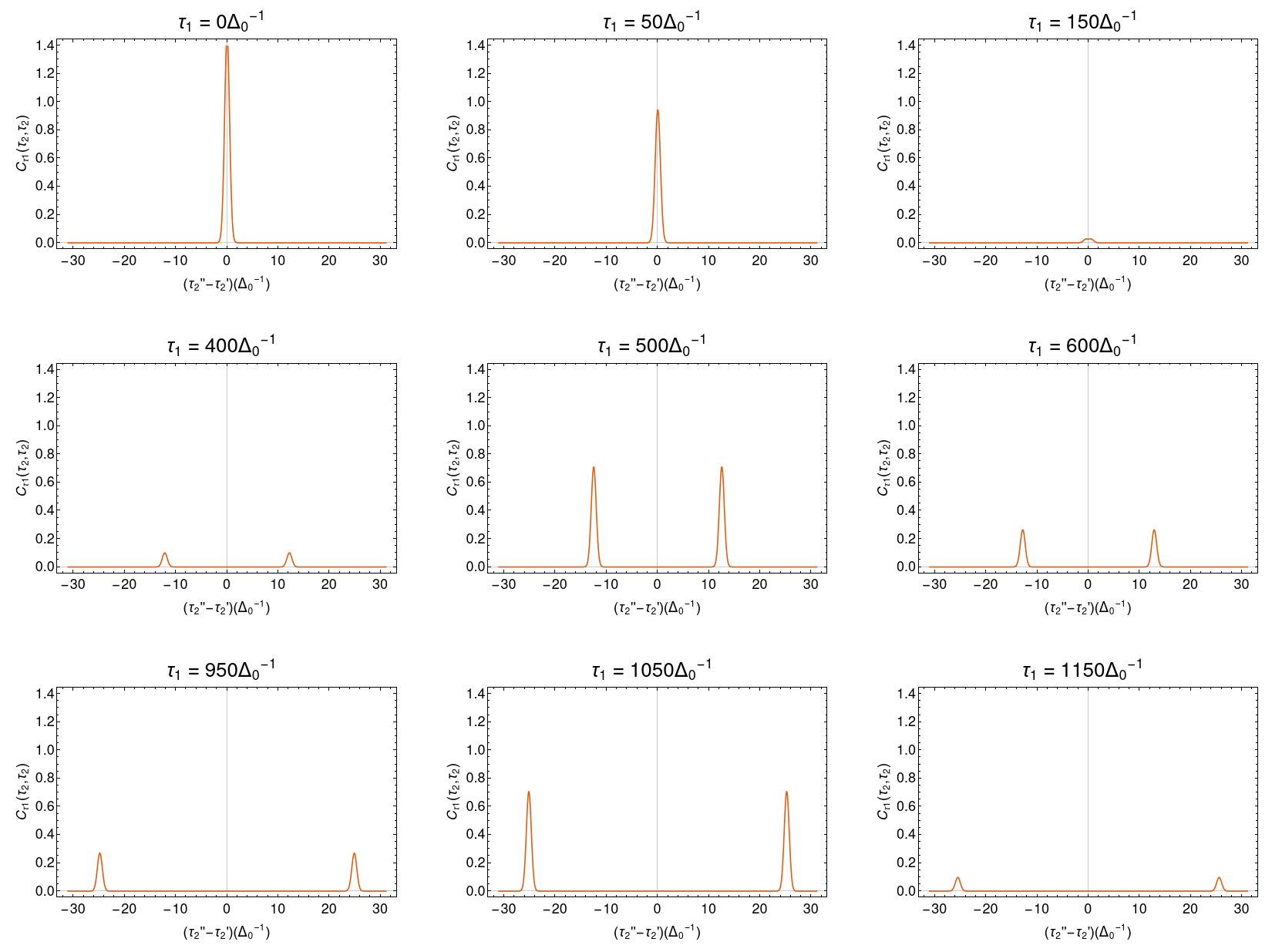}
    \caption{Visualization of the same cross term contribution in the ``anti-diagonal'' section $|C_{\tau_1}(\tau^* +\Delta\tau_2/2,\tau^* -\Delta\tau_2/2)|$ as a function of the time difference $\Delta\tau_2 \equiv \tau_2''-\tau_2'$. Again, we see that the peaks of these terms initially move off-diagonal where they quickly become suppressed. Then, in much later times they periodically revive as they occur for time differences $|\tau_2'-\tau_2''| \simeq 2\pi N/\omega_c$ ($N\in \mathbb{N}$). }
     \label{p21 diag mag drift}
\end{figure*}

A last feature which is worth highlight is the behavior of the cross term contribution in the ``anti-diagonal'' section, i.e., $|C_{\tau_1}(\tau^* +\Delta\tau_2/2,\tau^* -\Delta\tau_2/2)|$, as a function of the time difference $\Delta\tau_2 \equiv \tau_2''-\tau_2'$. As can be seen in Fig.~\ref{p21 diag mag drift}, the peaks of these terms initially move off-diagonal quickly becoming suppressed. At later times, however, they periodically revive as  time differences $|\tau_2'-\tau_2''| \simeq 2\pi N/\omega_c$, $N\in \mathbb{N}$.


\section{Discussion} \label{conclusions}

In this work, we have extended the formal developments of the spacetime-covariant approach to quantum clocks introduced in \cite{dudu}.  We have shown that, for free clocks and for clocks coupled to stationary external fields, we necessarily recover a unitary global time evolution with respect to the global foliation choice in which the field is stationary, 
provided that our clock states do not mix positive and negative energy modes. This is a consequence of the unitarity of the local time evolution of each clock.

We have also analyzed more general applications of the formalism in which quantum aspects are more manifest.  The new applications that we considered involved inertial and accelerated clocks prepared in coherent superpositions of quasiclassical states $\ket{\psi'}$ and $\ket{\psi''}$, i.e., 
$$\ket{\varphi} = \ket{\psi'} + e^{i\phi}\ket{\psi''}.$$ These superpositions allowed us to probe more distinctively quantum features arising in our formalism when we evaluate the time dilation between two clocks, both for their conditional probabilities $P(\tau_2|\tau_1)$ and their quantum coherences, which manifest in the cross terms between both semiclassical branches $\ket{\psi'}$ and $\ket{\psi''}$. 
By analyzing the quantum coherences, We have shown that for short conditional times, $\tau_1 \lesssim \Delta_0^{-1}$ (when both worldfunctions overlap significantly for $\tau_2' \simeq \tau_2''$): {\bf (i)} the cross terms peak approximately near the average time dilation, and {\bf (ii)} one can find interference effects directly in proper time measurements, which are sensitive to the relative phase $\phi$. For nearly orthogonal worldfunctions, however, these direct interference effects vanish. Still, in a case such as the one we considered in Sec.~\ref{superpositions of accelerations}, where each semiclassical branch describes compact periodic motion, these worldfunctions may still overlap for \textit{different} proper times $\tau_2' \neq \tau_2''$, giving rise to nontrivial coherences and indirect interference effects, which could be measured in an observable complementary to proper time.

\begin{figure}[H]
    \centering 
    \includegraphics[width=0.94\linewidth]{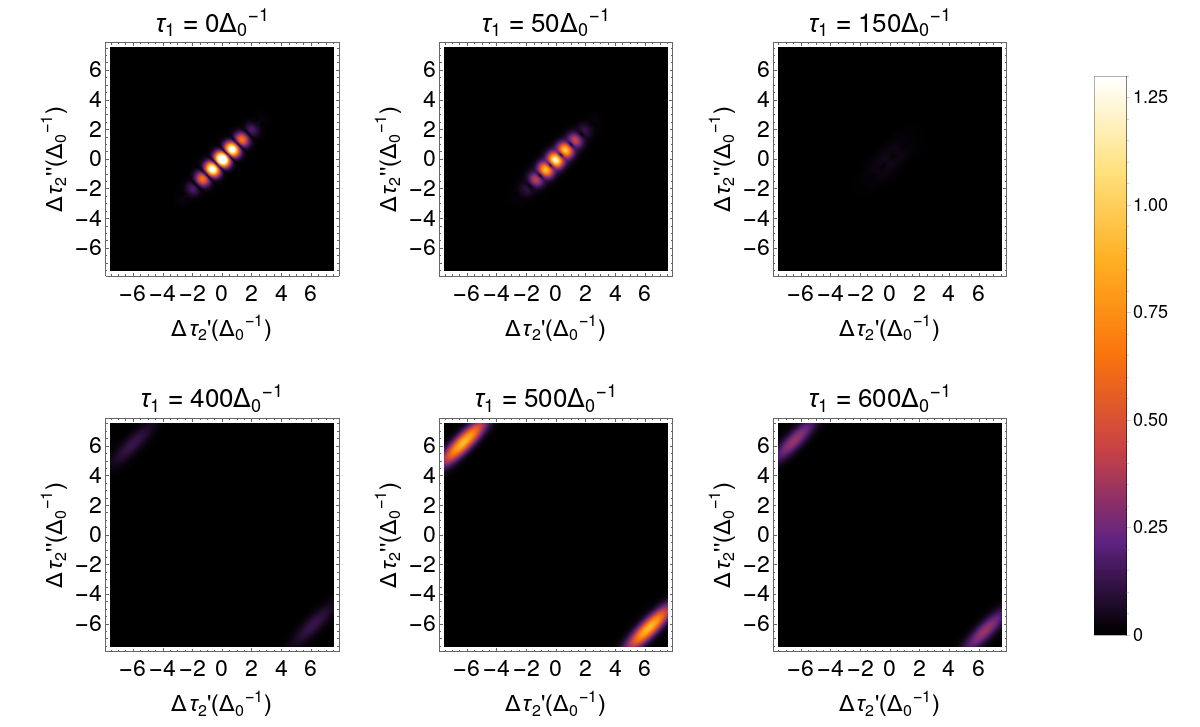}
     \caption{ Total contribution from the cross terms $|C_{\tau_1}(\tau_2',\tau_2'')|$ evolved for large times $\tau_1\gg\Delta_0^{-1}$. The peaks of these terms initially moves off-diagonal where they quickly become suppressed. Then, in much later times they periodically revive as they occur for time differences $|\tau_2'-\tau_2''| \simeq 2\pi N/\omega_c$ ($N\in \mathbb{N}$).}
     \label{p21 full mag drift}
\end{figure}

Those results allow us to make a more direct comparison with the notion of Quantum Time Dilation (QTD) introduced in \cite{smithQC1}. Similarly to their formalism, ours predicts phase-dependent proper time conditional probabilities $P(\tau_2|\tau_1)$ only when the prepared states have some partial overlap. Differently from their formalism, however, ours allowed us to compute the full quantum conditional time operator $\rho_{\tau_2|\tau_1}$ which, in some cases, bears nontrivial off-diagonal coherences between different values of conditional time dilation. We emphasize, such coherences between different proper times are precisely what could allow the descriptions of processes with indefinite causal order \cite{ICO1, ICO2}, which are relevant both conceptual point of view (e.g. in the quantum gravity phenomenology) and in practice for implementing protocols which exploit this feature.


\acknowledgments
EO research was fully funded by  S\~{a}o Paulo Research Foundation (FAPESP) under the Grants \#2022/00034-1 and \#2023/05830-3. AL research was partially funded  S\~{a}o Paulo Research Foundation (FAPESP) under the Grant \#2026/28398-8.



\bibliography{bib}

\end{document}